\documentclass[aps,prl,reprint,superscriptaddress,longbibliography,floatfix]{revtex4-2}
\usepackage[T1]{fontenc}
\usepackage[utf8]{inputenc}
\usepackage{amsmath,amssymb,graphicx,textcomp,bm}
\usepackage[hidelinks]{hyperref}
\newcommand{\runin}[1]{\par\textit{#1.---}\ignorespaces}
\begin{document}
\newcommand{\ArticleTitle}{Single-Photon Emission from Near-Surface Donor--Acceptor Pairs in a Disordered Array of Hydrogenated Diamond Nanopillars}

\title{\ArticleTitle}
\author{A.~M.~Romshin}
\email[Corresponding author: ]{alex_31r@mail.ru}
\affiliation{Prokhorov General Physics Institute of the Russian Academy of Sciences, 119991 Moscow, Russia}
\author{M.~Yu.~Sinitskaya}
\affiliation{Prokhorov General Physics Institute of the Russian Academy of Sciences, 119991 Moscow, Russia}
\author{A.~P.~Bolshakov}
\affiliation{Prokhorov General Physics Institute of the Russian Academy of Sciences, 119991 Moscow, Russia}
\author{A.~A.~Zhivopistsev}
\affiliation{Prokhorov General Physics Institute of the Russian Academy of Sciences, 119991 Moscow, Russia}
\author{M.~M.~Kulagina}
\affiliation{Ioffe Institute, St. Petersburg 194021, Russia}
\author{D.~M.~Kolesnikova}
\affiliation{Ioffe Institute, St. Petersburg 194021, Russia}
\author{Yu.~M.~Zadiranov}
\affiliation{Ioffe Institute, St. Petersburg 194021, Russia}
\author{O.~S.~Kudryavtsev}
\affiliation{Prokhorov General Physics Institute of the Russian Academy of Sciences, 119991 Moscow, Russia}
\author{A.~V.~Gritsienko}
\affiliation{P. N. Lebedev Physical Institute of the Russian Academy of Sciences, 53 Leninskiy Pr., Moscow 119991, Russia}
\author{A.~I.~Galimov}
\affiliation{Ioffe Institute, St. Petersburg 194021, Russia}
\author{A.~S.~Gusev}
\affiliation{National Research Nuclear University MEPhI, 31 Kashirskoe Sh., Moscow 115409, Russia}
\author{A.~A.~Toropov}
\affiliation{Ioffe Institute, St. Petersburg 194021, Russia}
\author{V.~G.~Ralchenko}
\affiliation{Prokhorov General Physics Institute of the Russian Academy of Sciences, 119991 Moscow, Russia}
\author{I.~I.~Vlasov}
\affiliation{Prokhorov General Physics Institute of the Russian Academy of Sciences, 119991 Moscow, Russia}

\begin{abstract}
We demonstrate individually addressable near-surface donor–acceptor pairs (DAPs) in hydrogen-terminated diamond nanopillars exhibiting narrowband single-photon emission at room temperature with saturation powers down to 2 \ensuremath{\mu}W (eqv. 0.8 kW/cm\ensuremath{{}^{2}}). Cross-antibunching between spectral components reveals mutually exclusive emission channels, consistent with multiple nitrogen donors coupled to a shared surface acceptor state. Power-dependent spectral redshifts, broadening, and opposite trends in photon bunching on microsecond and millisecond timescales suggest a key role of the local charge environment, whose control may enable stable, low-power single-photon sources.
\end{abstract}
\maketitle
The development of compact and stable single-photon sources (SPSs) is one of the key challenges in advancing quantum communications and photonic quantum computing~\cite{ref01,ref02}. Diamond color centers have attracted considerable attention owing to their photostability and ability to operate at room temperature, as demonstrated in early studies of individual nitrogen-vacancy (NV) centers~\cite{ref03}. Subsequent research has focused on identifying narrowband emitters with a large fraction of their emission in the zero-phonon line (ZPL), including group-IV-related vacancy centers: SiV~\cite{ref04}, GeV~\cite{ref05}, SnV~\cite{ref06}, and PbV~\cite{ref07}. Narrowband single-photon emission with a suppressed broad phonon sideband has also been observed from LX and IL1 centers, whose microscopic nature remains under debate~\cite{ref08,ref09}. For practical applications, the performance of such sources critically depends on the combination of controllable spectral properties, single-photon purity, brightness, and excitation power requirements.

Beyond intracenter electronic transitions, radiative recombination of donor--acceptor pairs can provide an alternative mechanism for narrowband single-photon emission. In such systems, both the transition energy and the recombination rate depend on the spatial separation between the donor and acceptor, offering opportunities to control emission through the pair geometry and its charge environment. In our previous studies of hydrogen-terminated HPHT nanodiamonds, we proposed, with supporting experimental evidence, that narrow photoluminescence (PL) lines arise from the recombination of DAPs formed by substitutional nitrogen donors in the diamond bulk and surface acceptor states, presumably of molecular origin and associated with atmospheric adsorbates. At room temperature, individual emitters exhibited linewidths of 0.5--2 nm, photon count rates exceeding 1 Mcps, and pronounced photon antibunching with \(g^{(2)}(0)<0.1\)~\cite{ref10}. Similar single-photon sources were subsequently discovered in the near-surface regions of natural diamonds rich in nitrogen and hydrogen~\cite{ref11}. These findings establish near-surface DAPs as a competitive platform for the development of room-temperature narrowband SPSs.

To control the spatial separation between donors and surface acceptors, we previously proposed a structure comprising a nominally undoped CVD diamond nanolayer grown on a nitrogen-rich HPHT diamond single crystal~\cite{ref12}. The thickness of the epitaxial layer governs the spatial separation between nitrogen donors in the bulk and acceptor states at the hydrogen-terminated surface. While the spectral and recombination dynamics of DAP ensembles in this structure have previously been investigated, the photophysics of individual emitters remains largely unexplored.

\begin{figure}[tbp]
\centering
\includegraphics[width=\columnwidth]{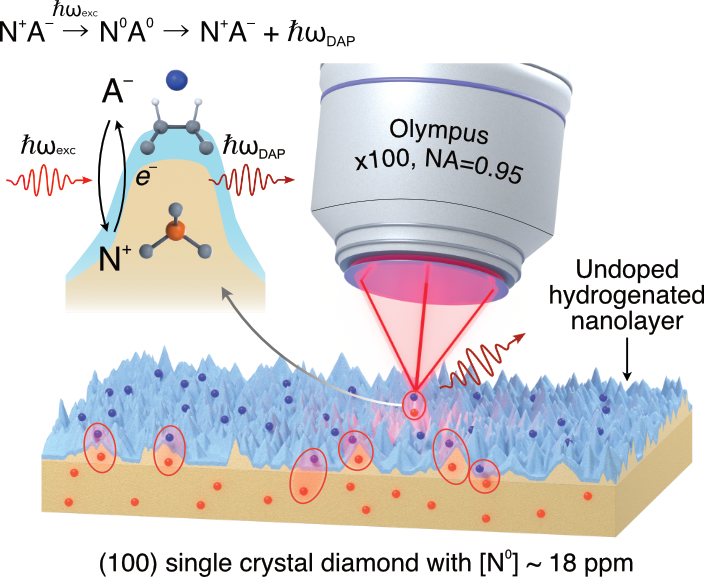}
\caption{Schematic illustration of the sample structure and optical addressing of near-surface donor--acceptor pairs. A disordered array of diamond nanopillars is formed by RIE etching of a nitrogen-rich (100)-oriented HPHT diamond substrate, followed by homoepitaxial growth of a nominally undoped CVD diamond layer and surface hydrogenation. DAPs comprise substitutional nitrogen donors in the HPHT substrate and surface acceptor states. The inset illustrates the proposed optical excitation and radiative recombination cycle.}
\label{fig:1}
\end{figure}

In this work, we investigate the optical properties of individual DAPs in a CVD nanolayer/HPHT single-crystal diamond structure with a nanostructured hydrogen-terminated surface (Fig.~\ref{fig:1}). In a planar geometry, the high refractive index of diamond limits light extraction efficiency due to total internal reflection~\cite{ref13}. To mitigate this limitation and facilitate optical addressing of individual emitters, a disordered array of nanopillars is fabricated on the diamond surface. Using confocal microscopy and spectroscopy combined with polarization-resolved and spectrally resolved photon-correlation measurements, we elucidate the spectral structure of individual DAP emitters and investigate how optical excitation affects the interaction between the recombining pair and its local charge environment.

\runin{DAP formation in disordered diamond nanopillars}Diamond nanostructuring and near-surface DAP formation followed the fabrication procedure described in detail in Sec.~S1 of the Supplemental Material~\cite{supplemental}. Briefly, a disordered array of diamond nanopillars was fabricated on a single-crystal HPHT diamond plate with a substitutional nitrogen concentration of approximately 18 ppm using lithography and oxygen plasma etching. A diamond layer without intentional nitrogen doping was then homoepitaxially grown on the nanostructured surface, followed by hydrogen plasma treatment. This approach, developed in our previous work~\cite{ref12}, is designed to spatially separate nitrogen donors in the HPHT substrate from acceptor states at the outer hydrogen-terminated surface.

\begin{figure}[tbp]
\centering
\includegraphics[width=0.85\columnwidth]{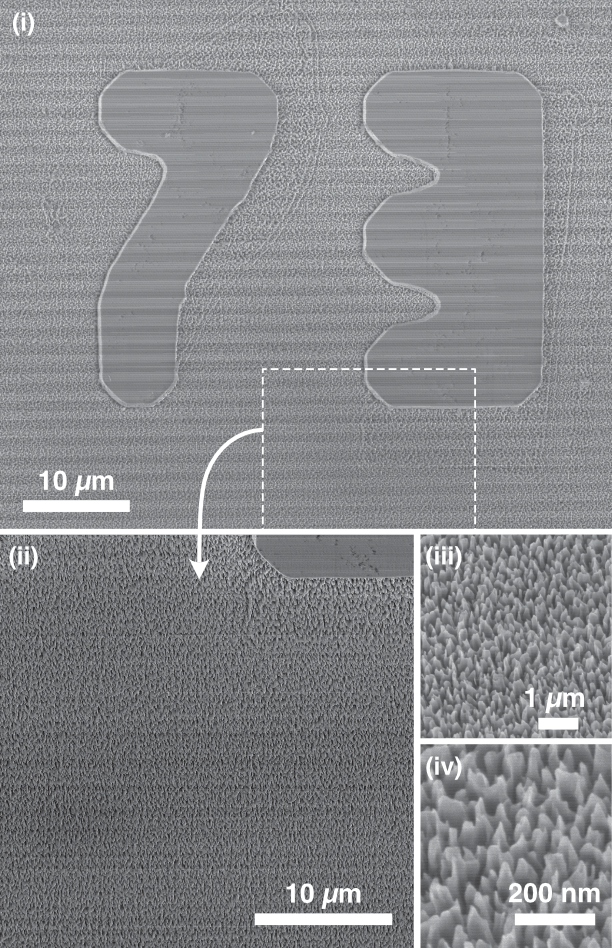}
\caption{SEM images of the RIE-etched surface of nitrogen-rich (100)-oriented HPHT diamond after homoepitaxial growth of a nominally undoped CVD diamond layer. Images at increasing magnification (i--iv) reveal a disordered array of tapered diamond nanopillars surrounding numeral-shaped microstructures used as fiducial markers for optical measurements. Panels (i, ii) show top views; panels (iii, iv) were acquired at a sample tilt of 30\ensuremath{{}^\circ}.}
\label{fig:2}
\end{figure}

The morphology of the nanostructured surface is revealed by scanning electron microscopy (SEM) images (Fig.~\ref{fig:2}i--iv). The top-view images (i, ii) show numeral-shaped microstructures (``7'' and ``3'') with relatively smooth, flat top surfaces surrounded by a dense array of randomly arranged nanopillars. The nanoscale surface relief extends across the etched regions up to the boundaries of the microstructures. SEM images acquired at a sample tilt angle of 30\ensuremath{{}^\circ} (iii, iv) reveal the elongated morphology of the nanopillars and their tapering toward the tips. The characteristic lateral dimensions of the nanopillars are 30--50 nm, while their heights, estimated by accounting for the sample tilt angle, are approximately 100--200 nm. Individual nanopillars vary in their lateral dimensions, degree of tapering, and tip morphology. A comparison of SEM images acquired before and after CVD growth revealed no discernible changes in the overall morphology or characteristic lateral dimensions of the nanopillars. Given the spatial resolution of SEM, this observation allows us to estimate an upper limit of approximately 5 nm for the thickness of the deposited layer.

\begin{figure*}[t!]
\centering
\includegraphics[width=1.04\textwidth]{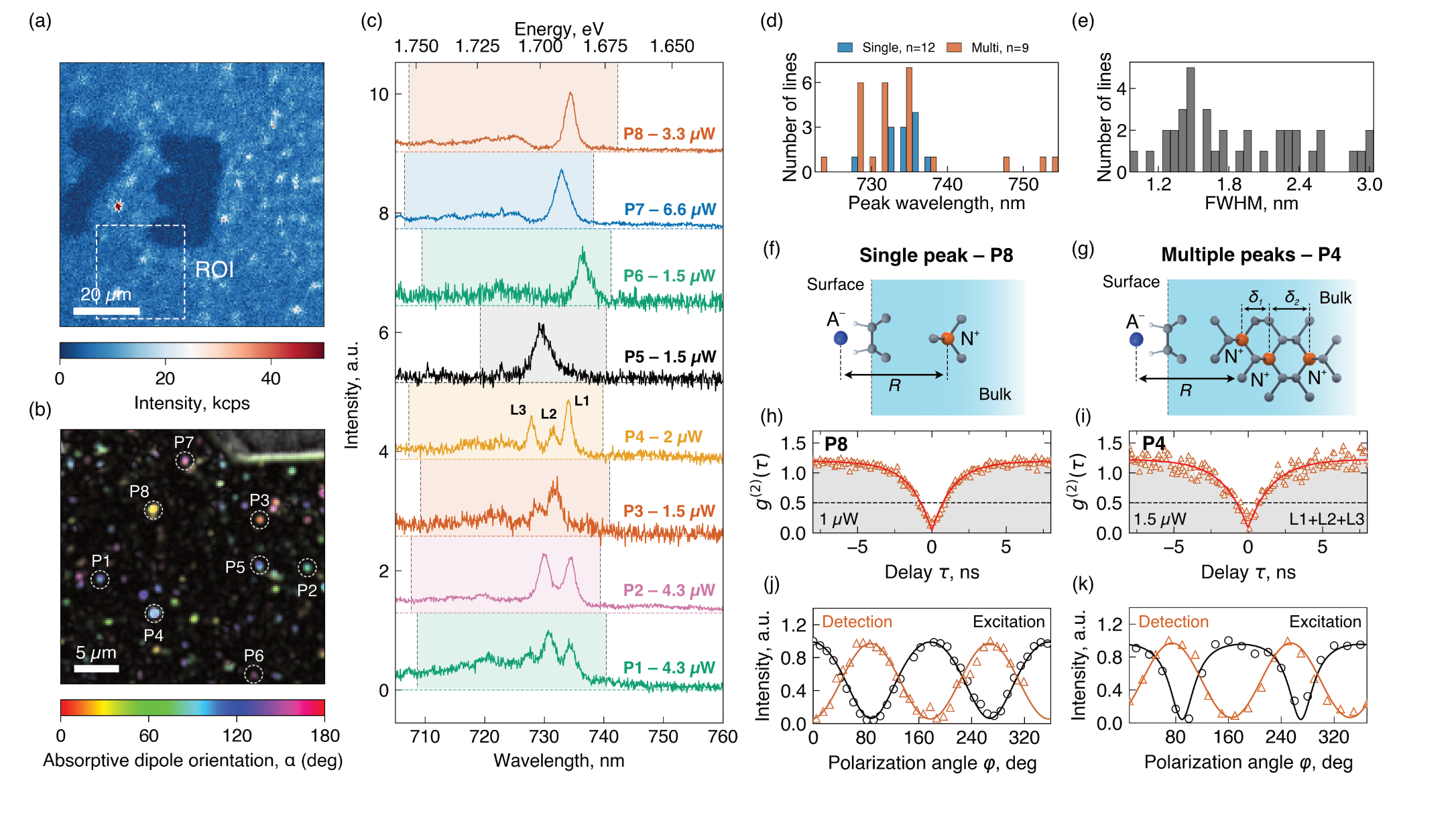}
\caption{Spectral and single-photon emission properties of individual emitters in a disordered array of diamond nanopillars. (a) Overview confocal PL map of the surface region containing numeral-shaped microstructures (``73''); the dashed outline indicates the region of interest (ROI). (b) PL map of the selected region with color-coded angles \(\alpha \) of linear excitation polarization at which the PL intensity reaches its maximum; the angle is defined modulo 180\ensuremath{{}^\circ}. (c) Representative PL spectra of eight spatially isolated emitters, P1--P8 (marked in panel b), recorded under 660 nm excitation at the powers indicated in the panel. The spectra comprise those dominated by a single narrow emission line and those exhibiting multiple narrow spectral components. Shaded areas indicate the spectral windows selected for measurements of the second-order correlation function \(g^{(2)}(\tau)\). The upper axis shows the corresponding photon energy. (d) Distributions of spectral peak positions for emitters with single (blue) and multiple (orange) spectral components; \(n\) denotes the number of PL spots. (e) Distribution of emission linewidths (full width at half maximum, FWHM). (f, g) Proposed configurations comprising a single surface acceptor and either one (f) or multiple (g) nitrogen donors to account for single- and multicomponent emission, respectively. \(R\) denotes the distance between the acceptor and the nearest donor; \(\delta _{1}\) and \(\delta _{2}\) denote successive donor displacements along the depth direction relative to the surface. A\ensuremath{{}^{-}} and N\ensuremath{{}^{+}} represent the charge states of the acceptor and donor after recombination. (h, i) Second-order correlation functions \(g^{(2)}(\tau )\) of emitters P8 and P4 measured at excitation powers of 1 and 1.5 \ensuremath{\mu}W, respectively. For P4, the combined emission from components L1 + L2 + L3 was detected. The horizontal dashed lines indicate \(g^{(2)}(0)=0.5\). (j, k) Polarization dependences of PL from emitters with single (j) and multiple (k) spectral components: black circles correspond to varying the excitation polarization angle, and orange triangles to varying the analyzer angle in the detection channel. Solid curves in panels h--k represent fits to the experimental data.}
\label{fig:3}
\end{figure*}

\runin{Photoluminescence of individual DAPs}DAP photoluminescence was investigated using confocal microscopy and spectroscopy under 660 nm excitation. At an excitation power of only 1 \ensuremath{\mu}W, numerous bright, diffraction-limited PL spots were observed throughout the investigated nanostructured region (Fig.~\ref{fig:3}a). Under the conditions investigated, no DAP-related PL was detected from the flat top surfaces of the numeral-shaped microstructures. The observation of DAP emission under these excitation conditions is consistent with a characteristic donor--acceptor separation of a few nanometers within the framework of the previously proposed selective resonant excitation model (see Sec.~S4 of the Supplemental Material~\cite{supplemental})~\cite{ref12}.

Figure~\ref{fig:3}b shows a PL map with color-coded orientations of the effective excitation dipoles. The angle \(\alpha \) denotes the orientation of the linear excitation polarization at which the PL intensity is maximal and is defined in the range from 0\ensuremath{{}^\circ} to 180\ensuremath{{}^\circ}. The color variation among individual emission spots reflects the diversity of effective excitation axes of individual DAPs in regions with different local surface orientations.

Analysis of 21 spatially isolated emission spots reveals two characteristic types of PL spectra. The first type is dominated by a single narrow emission line with a linewidth of approximately 1--3 nm, typically located in the 733--735 nm spectral range. This line is accompanied by a broad underlying spectral pedestal extending approximately 15--20 nm toward shorter wavelengths. Spectra of the second type exhibit multiple narrow components, commonly three, separated by 7--10 meV and superimposed on a similar spectral pedestal. Representative spectra of four emitters from each group are shown in Fig.~\ref{fig:3}c. For the spectral components in the 733--735 nm range, the energy detuning from the excitation photon energy is 187--192 meV. This is consistent with the characteristic energy offset of approximately 180 meV observed for near-surface DAPs and attributed to emission in a local phonon replica upon resonant excitation of the pair~\cite{ref11,ref12}.

\runin{Single-photon statistics and polarization}The presence of multiple spectral components within a single diffraction-limited PL spot does not, by itself, establish that they originate from a common quantum system. This question can be addressed through spectrally resolved photon-correlation measurements. The second-order autocorrelation functions of the single-component emitter P8 and the multicomponent emitter P4 approach zero at \(\tau =0\) (Fig.~\ref{fig:3}h, i). For P4, the measurements were performed over a spectral window encompassing all resolved narrow emission lines. Additionally, spectrally resolved cross-correlation functions were measured for the L1--L2, L2--L3, and L1--L3 components (see Fig.~S3 in the Supplemental Material~\cite{supplemental}). All pairs of emission lines exhibit photon antibunching at \(\tau =0\), as well as bunching amplitudes and characteristic times comparable to those observed for both individual spectral components and the spectrally integrated signal. Taken together, these observations are inconsistent with a simple superposition of emission from independent emitters and indicate mutually exclusive emission channels within a common quantum system.

The dependences of PL intensity on the excitation and detection polarization angles for the same two emitters are presented in Fig.~\ref{fig:3}j, k. The minimum intensities are approximately 3--5\% of their respective maximum values, corresponding to a polarization visibility of 
\[V=\frac{I_{\mathrm{max}}-I_{\mathrm{min}}}{I_{\mathrm{max}}+I_{\mathrm{min}}}\approx 0.91-0.94.\]
 For P4, the intensities of all three spectral components vary synchronously upon rotation of both the excitation polarization and the analyzer, indicating a common effective optical orientation of the emission channels (see Fig.~S4 in the Supplemental Material~\cite{supplemental}). For some emitters, the excitation-polarization dependence deviates from the conventional \(\cos^{2}(\phi-\phi_{0})\) form and is qualitatively consistent with partial saturation of the dipole transition (see Sec. S3 A of the Supplemental Material~\cite{supplemental})~\cite{ref14}. The excitation and emission polarization axes are rotated relative to each other by approximately 80--85\ensuremath{{}^\circ}.

Multicomponent single-photon emission can be explained by a model involving multiple nitrogen donors located at similar depths and coupled to a common spatially extended surface acceptor state (Fig.~\ref{fig:3}g). The common acceptor state may account for the similar transition dipole orientations despite differences in donor depths, whereas multiple spatially separated acceptors would generally be expected to give rise to different dipole orientations. Assuming that the donor and acceptor wavefunctions overlap predominantly along the surface normal, differences in the depths of the N\ensuremath{{}^{+}} give rise to recombination channels with different Coulomb contributions to the transition energy 
\[E(R)=E_{\infty}+\frac{e^2}{4\pi\varepsilon\varepsilon_0R}.\]
 For two N\ensuremath{{}^{+}} separated by a distance \(\delta \) along the surface normal, the corresponding energy difference is 
\[\Delta E=\frac{e^2}{4\pi\varepsilon\varepsilon_0}\frac{\delta}{R(R+\delta)}.\]
 For \(\varepsilon =5.7\) and \(R=2-5\) nm, the experimentally observed energy separation of approximately 7 meV between individual spectral components corresponds to a difference in donor depths of \(\delta \approx 0.12-0.8\) nm, i.e., a few atomic-plane spacings of \(a/4\approx 0.089\) nm along the [100] crystallographic direction. Such donor configurations are generally consistent with the measured nitrogen concentration of 18 ppm (probability estimates based on a nearest-neighbor model are provided in the Supplemental Material~\cite{supplemental}). Recombination through any of these channels fills the common spatially extended acceptor state, thereby blocking the remaining transitions until the recombination cycle is reinitiated by optical excitation. This mechanism accounts for the similar photon-correlation dynamics observed in both autocorrelation measurements of the integrated emission and cross-correlation measurements between individual spectral components. Single-component PL spectra arise when no neighboring N\ensuremath{{}^{+}} are available to form additional recombination channels with the acceptor state of the resonantly addressed pair (Fig.~\ref{fig:3}f).

\begin{figure}[tbp]
\centering
\includegraphics[width=\columnwidth]{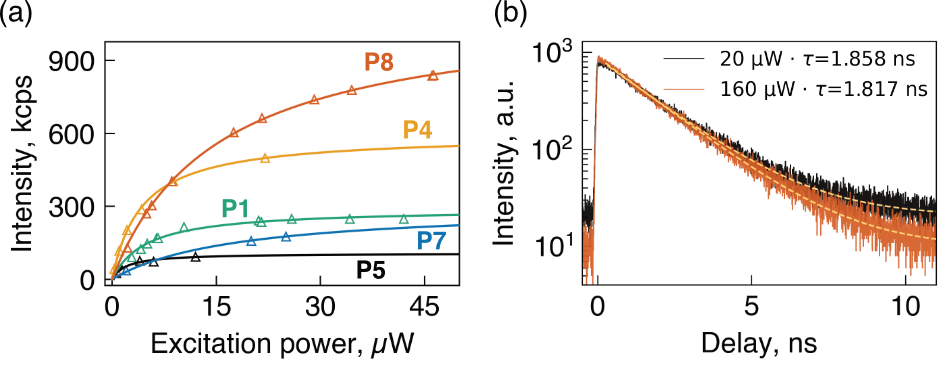}
\caption{PL saturation behavior and characteristic lifetimes of individual DAP emitters. (a) Dependences of the detected PL intensity on the excitation power at 660 nm for individual emitters, following the color scheme adopted in Fig.~\ref{fig:3}c. Symbols represent experimental data; solid curves are fits to the saturation function \(I(P)=I^{\infty}P/(P+P_{\mathrm{sat}})\). (b) Representative PL decay curves of an individual DAP emitter recorded using time-correlated single-photon counting (TCSPC) at average pulsed excitation powers of 20 \ensuremath{\mu}W (black) and 160 \ensuremath{\mu}W (orange). Dashed lines represent biexponential fits to the experimental data, yielding average PL decay times of 1.86 and 1.82 ns, respectively.}
\label{fig:4}
\end{figure}

\runin{Saturation and PL decay}The PL intensity as a function of excitation power for five individual emitters is presented in Fig.~\ref{fig:4}a. The experimental data are fitted using the saturation function \(I(P)=\frac{I^{\infty }P}{P+P_{\mathrm{sat}}}\), where \(I^{\infty }\) is the saturation intensity and \(P_{\mathrm{sat}}\) is the saturation power. The characteristic saturation powers extracted from the experimental curves are approximately 5--10 \ensuremath{\mu}W, with values as low as 2 \ensuremath{\mu}W (corresponding to a power density of 0.8 kW/cm\ensuremath{{}^{2}}) for individual emitters. The maximum detected photon count rate reaches approximately 1.1 Mcps. The fit parameters are summarized in Table~\ref{tab:saturation}. The variation in emitter brightness may reflect differences in excitation and collection efficiencies, as well as in the fraction of time during which the optical cycling is possible.

\begin{table}[t]
\caption{Saturation parameters of five individual DAP emitters under continuous-wave excitation at 660 nm. The detected saturation count rate \(I^{\infty }\) and saturation power \(P_{\mathrm{sat}}\) were extracted by fitting the curves in Fig.~\ref{fig:4}a to \(I(P)=\frac{I^{\infty }P}{P+P_{\mathrm{sat}}}\). The last column lists the corresponding saturation power densities. Values are reported with fitting uncertainties.}
\label{tab:saturation}
\begin{ruledtabular}
\begin{tabular}{lccc}
Emitter & $I^{\infty}$ (kcps) & $P_{\mathrm{sat}}$ (\textmu W) & \shortstack{Power density\\(kW\,cm$^{-2}$)} \\
\hline
P1 & $291.1\pm 8.1$ & $4.9\pm 0.5$ & $2.0\pm 0.2$ \\
P4 & $595.3\pm 8.8$ & $4.3\pm 0.2$ & $1.7\pm 0.1$ \\
P5 & $107.2\pm 7.3$ & $2.0\pm 0.4$ & $0.8\pm 0.2$ \\
P7 & $301.2\pm 7.6$ & $17.8\pm 1.5$ & $7.1\pm 0.6$ \\
P8 & $1117.9\pm 8.5$ & $15.2\pm 0.3$ & $6.1\pm 0.2$ \\
\end{tabular}
\end{ruledtabular}
\end{table}

Figure~\ref{fig:4}b shows representative PL decay curves of an individual emitter under pulsed excitation at 650 nm with average excitation powers of 20 and 160 \ensuremath{\mu}W. The average PL decay times are 1.858 and 1.817 ns, respectively. An eightfold increase in excitation power reduces the average decay time by only \(\sim 40\) ps (2.2\%). The nanosecond-scale PL decay is consistent with the results of previous studies of near-surface DAPs~\cite{ref11,ref12}.

\begin{figure}[tbp]
\centering
\includegraphics[width=0.9\columnwidth]{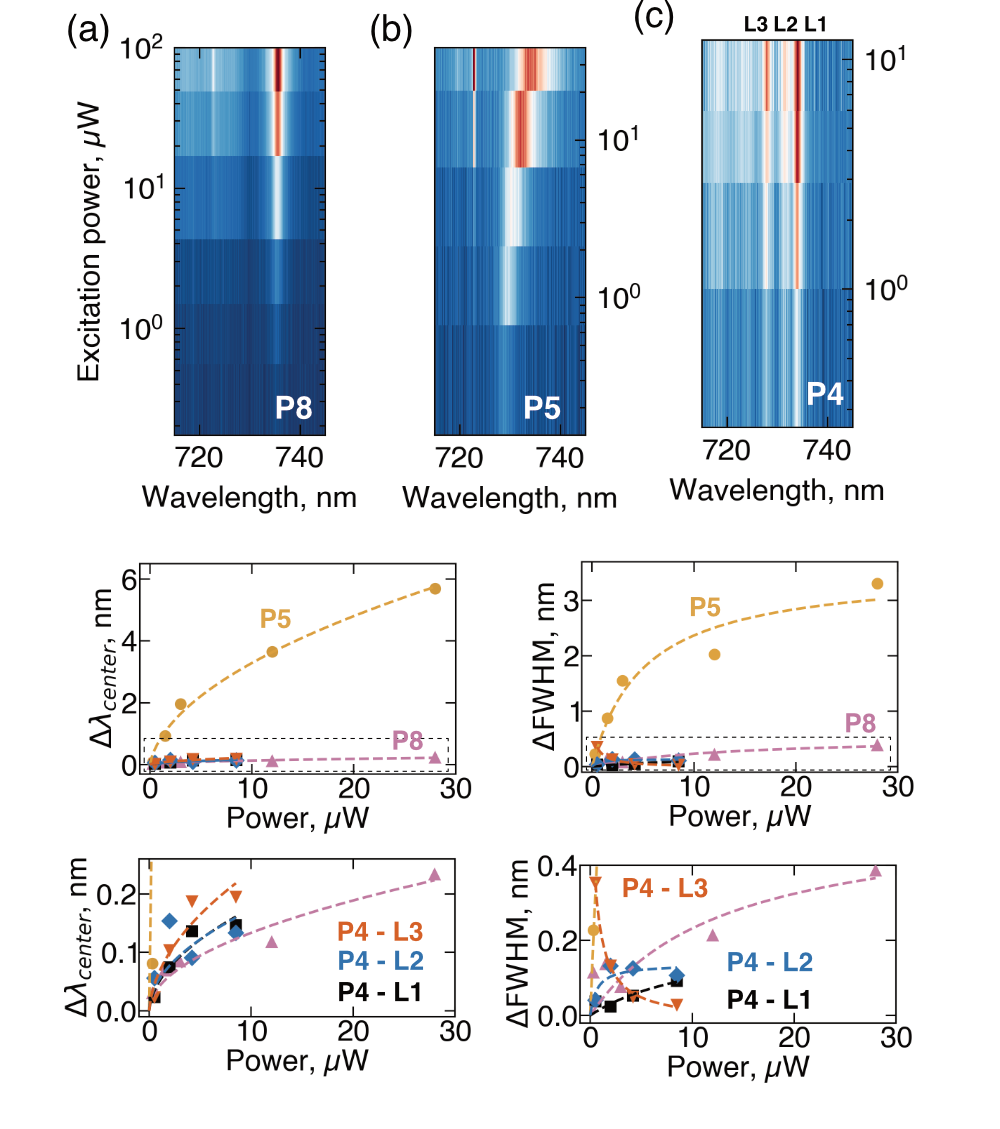}
\caption{Excitation-power dependence of the PL spectra of individual DAP emitters. (a--c) Normalized PL intensity maps showing the spectral evolution of emitters P8 (a) and P5 (b) with single emission lines and emitter P4 (c) with multiple narrow spectral components, previously introduced in Fig.~\ref{fig:3}. (d, e) Changes in spectral peak positions (d) and linewidths (full width at half maximum, FWHM) (e) extracted by fitting the PL spectra with Gaussian components. Solid curves in panels (d, e) represent fits to the saturating functions (see Sec.~S5 of the Supplemental Material~\cite{supplemental}).}
\label{fig:5}
\end{figure}

\runin{Power dependence of DAP spectra}The PL spectra of individual DAP emitters systematically evolve with excitation power. Figures~\ref{fig:5}a--c show the corresponding power-dependent spectra of emitters P8, P5, and P4, previously introduced in Fig.~\ref{fig:3}. For most spectral components, increasing the excitation power leads to a redshift and broadening of the emission lines. The changes in peak positions and linewidths extracted from Gaussian fits are presented in Fig.~\ref{fig:5}d, e. For most emitters, including P4 and P8, both the spectral shift and the increase in linewidth remain below 0.5 nm as the excitation power increases from 0.5 to 50 \ensuremath{\mu}W. A substantially stronger power dependence is observed for P5: its emission line redshifts by approximately 5 nm, while the FWHM nearly doubles, reaching 6 nm at 50 \ensuremath{\mu}W. At a wavelength of approximately 734 nm, such a spectral shift corresponds to a decrease in the transition energy of approximately 11 meV.

The observed redshift and line broadening may arise from several mechanisms, including local heating, changes in lattice strain, redistribution of intensity among unresolved optical transitions, or photoinduced reconfiguration of the local charge environment. Heating can indeed induce both spectral shifts and line broadening~\cite{ref15}. However, given the low excitation powers employed and the high thermal conductivity of the single-crystal diamond substrate, this mechanism appears unlikely. Static strain may determine the initial spectral positions of the optical transitions, as demonstrated for diamond color centers~\cite{ref16}. Explaining their power-dependent evolution, however, would require a change in the strain itself. A more plausible mechanism is photoinduced charge redistribution leading to a quasi-static Stark effect. Changes in the charge states of neighboring nitrogen centers (N\ensuremath{{}^{+}} and N\ensuremath{{}^{0}}) that are not directly involved in DAP recombination, as well as of N\ensuremath{{}_{2}} centers and surface charge traps, modify the local electric field, thereby shifting the transition energy of spatially separated donor--acceptor pairs. Fluctuations in the same charge environment may induce spectral diffusion and additional line broadening. Similar effects of photoinduced charge trapping on optical transitions have previously been reported for color centers in bulk diamond~\cite{ref17,ref18,ref19}.

Assuming that the forward transition rate is proportional to the excitation power while the reverse transition rate remains constant, the steady-state population fraction of photoactivated charge states is given by 
\[x(P)=\frac{n_{\mathrm{traps}}}{n_{\mathrm{sat}}}=\frac{P}{P+P_{c}}.\]
 Within the mean-field approximation, this dependence leads to a saturating parametrization of the optical transition energy. It is further assumed that an increase in the mean electric field is accompanied by an increase in its fluctuations. These considerations yield two types of saturating functions describing the transition energy and linewidth, respectively (see Sec.~S5 of the Supplemental Material~\cite{supplemental}): 
\[E(P)=E_{0}-Ax_{E}(P)-Bx_{E}^{2}(P),\]
 
\[x_{E}(P)=\frac{P}{P+P_{c,E}},\]
 
\[\Gamma _{\lambda }(P)=\sqrt{\Gamma _{\lambda ,0}^{2}+C_{\lambda }\frac{P}{P+P_{c,\Gamma }}}.\]
 Here, \(P_{c,E}\) and \(P_{c,\Gamma }\) are the characteristic powers governing the saturation of the spectral shift and line broadening, respectively, while \(A\), \(B\), and \(C_{\lambda}\) are effective parameters describing the photoinduced response.

\begin{figure*}[t!]
\centering
\includegraphics[width=0.9\textwidth]{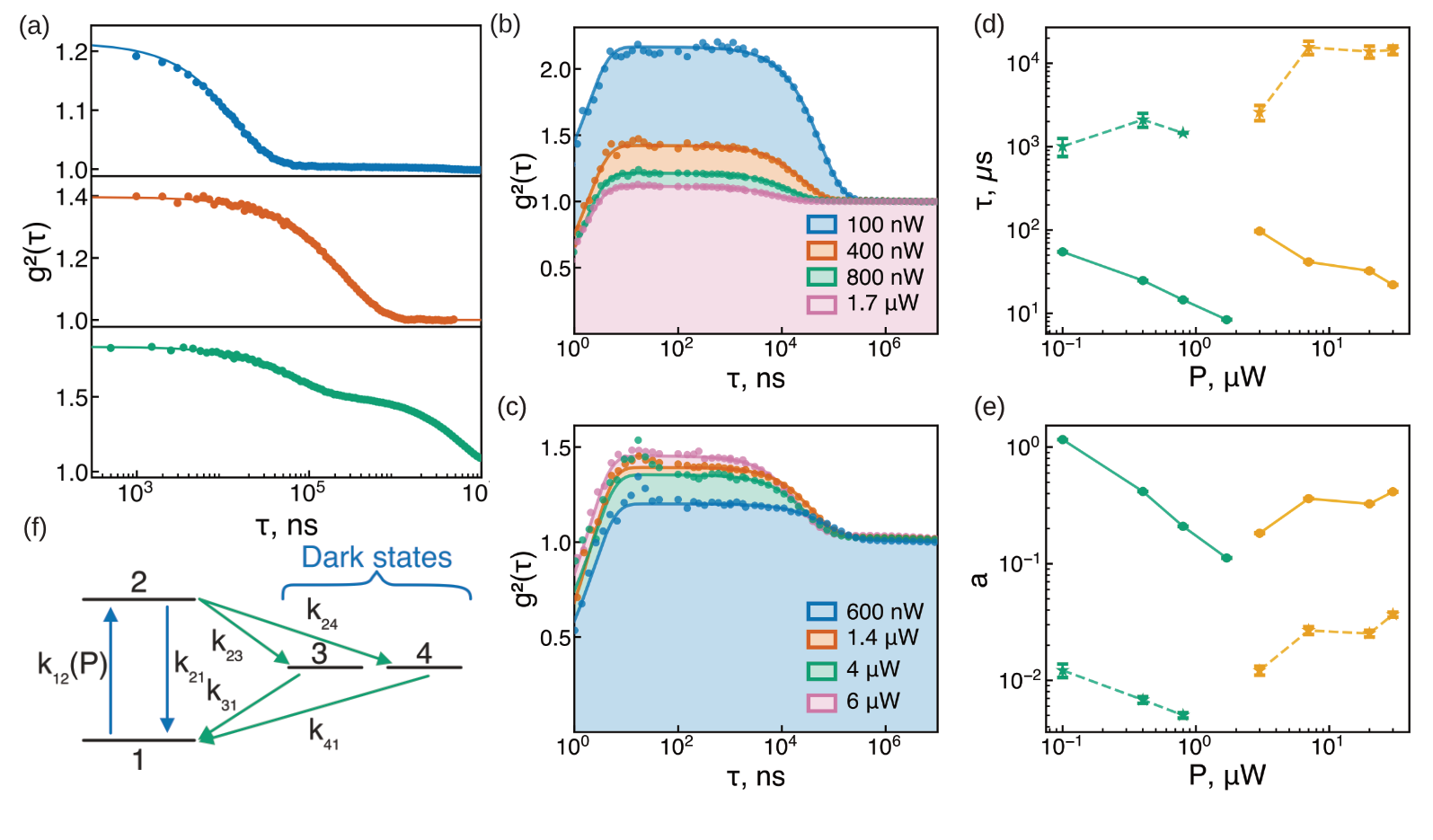}
\caption{Multiscale photon correlation dynamics of individual DAP emitters and their excitation-power dependence. (a) Three characteristic profiles of the second-order correlation function \(g^{(2)}(\tau )\): with a single resolved microsecond-scale bunching component (orange curve, 1.7 \ensuremath{\mu}W), with an additional weak millisecond-scale tail (blue curve, 0.8 \ensuremath{\mu}W), and with comparable contributions from microsecond- and millisecond-scale components (green curve, 1.7 \ensuremath{\mu}W). Second-order correlation functions at positive delay times for two representative DAP emitters, measured at different excitation powers. (d, e) Excitation-power dependences of the characteristic times \(\tau _{\mathrm{bl},i}\) (d) and amplitudes \(a_{i}\) (e) of the bunching components. Symbols in panels (a--e) represent experimental data and extracted parameters; solid curves in panels (a--c) represent fits to the multiexponential model described in the text. (f) Effective four-level kinetic model: states 1 and 2 constitute the optical cycle, while transitions from state 2 to dark configurations 3 and 4 interrupt photon emission until the system returns to state 1.}
\label{fig:6}
\end{figure*}

\runin{Multiscale photon bunching}The photon statistics of individual DAP emitters reveal slow dynamics on microsecond and millisecond timescales that substantially exceed the duration of the optical cycle. Figure~\ref{fig:6}a shows three characteristic photon-bunching decay profiles: one dominated by a short-lived component (orange), one exhibiting an additional weak long-lived tail (blue), and one characterized by a pronounced two-stage decay (green). The excitation-power dependences also fall into two distinct categories. For emitter P1, increasing the excitation power from 0.1 to 1.7 \ensuremath{\mu}W leads to a pronounced suppression of photon bunching (Fig.~\ref{fig:6}b), whereas for P2, bunching generally becomes more pronounced as the excitation power increases from 0.6 to 6 \ensuremath{\mu}W (Fig.~\ref{fig:6}c).

To extract the characteristic timescales and amplitudes, the second-order correlation function can be empirically expressed as a sum of an antibunching component and up to two bunching components~\cite{ref20}: 
\[\begin{aligned}&g^{(2)}(\tau )=1-C_{\mathrm{ab}}e^{-\left|\tau \right|/\tau _{\mathrm{ab}}}\\ &\quad +\sum_{i=1}^{m} a_{i}e^{-\left|\tau \right|/\tau _{\mathrm{bl},i}},\end{aligned}\]
 \(m=1,2\). Here, \(\tau _{\mathrm{ab}}\) characterizes the fast recovery of emission following photon detection, while \(a_{i}\) and \(\tau _{\mathrm{bl},i}\) denote the amplitudes and characteristic times of the slow relaxation components, respectively. For \(|\tau |\gg \tau _{\mathrm{ab}}\), the antibunching contribution becomes negligible, and the excess of \(g^{(2)}(\tau )\) over unity is governed by the bunching terms.

The excitation-power dependences of \(\tau _{\mathrm{bl},i}\) and \(a_{i}\) for P1 and P2 are presented in Fig.~\ref{fig:6}d, e. The results for the remaining emitters are provided in Fig.~S5 in the Supplemental Material~\cite{supplemental} and likewise reveal two principal types of response: suppression or enhancement of photon bunching with increasing excitation power.

These dynamics are analyzed within the framework of a four-level kinetic model (Fig.~\ref{fig:6}f). The ground state 1 and the radiative excited state 2 constitute the optical cycle. Transitions \(2\to 3\) and \(2\to 4\) interrupt photon emission, while transitions \(3,4\to 1\) restore the system's ability to undergo optical excitation. In the three-level limit, only one such relaxation pathway remains. The four-level model supports one fast and two slow relaxation modes, whose decay rates are determined by the nonzero eigenvalues of the full kinetic rate matrix. Consequently, \(\tau _{\mathrm{bl},i}\) characterize the collective relaxation of state populations and do not generally correspond to the residence times in individual dark states. Models incorporating multiple dark states have previously been employed to describe multiscale blinking dynamics in quantum dots and quantum emitters in hexagonal boron nitride and diamond~\cite{ref21,ref22,ref23}.

The opposite excitation-power dependences of photon-bunching parameters observed for different DAP emitters can be interpreted in terms of competing processes that populate and depopulate the dark states. Guo et al. qualitatively reproduced opposite power-dependent trends in bunching amplitudes using two simplified three-level models: one incorporating optically activated transitions \(2\to 3\) and \(3\to 1\), and the other assuming a constant transition rate for \(2\to 3\) and an optically assisted return transition \(3\to 1\)~\cite{ref20}. In the former case, photon bunching was enhanced, whereas in the latter it was suppressed. Thus, whether the bunching amplitude increases or decreases with excitation power depends on which transitions are optically activated.

A possible microscopic mechanism involves charge exchange with nearby nitrogen centers (N\ensuremath{{}^{0}}/N\ensuremath{{}^{+}}) not directly involved in the radiative recombination of the DAP under consideration. Carrier capture or loss may temporarily drive the DAP into a dark charge configuration. Photoactivated charge exchange with nearby nitrogen donors has previously been investigated for NV centers~\cite{ref24} and proposed as a mechanism responsible for the formation of dark charge states of SiV centers in nitrogen-rich diamond~\cite{ref19,ref25}. Variations in the spatial separation and energetic alignment with neighboring centers may give rise to different transition rates and relative contributions of the slow relaxation channels~\cite{ref19,ref24,ref25}. Within this picture, the enhancement of photon bunching shown in (Fig.~\ref{fig:6}c) may reflect an increased probability of charge escape, whereas the suppression shown in (Fig.~\ref{fig:6}b) may result from photoinduced filling of a neighboring trap or reconfiguration of the local electrostatic potential, reducing the probability of charge escape.

The near-surface two-dimensional hole gas (2DHG) may also participate in these dynamics by acting as a carrier reservoir that modifies charge-exchange rates and electrostatic barriers for carrier capture~\cite{ref26}. Its role depends on the local compensation of surface acceptors by near-surface donors~\cite{ref27}. Excitation transfer to a neighboring DAP is another possible mechanism; however, to account for prolonged dark intervals, such a process must be accompanied by the formation of a long-lived configuration that blocks the optical cycle. The spatial isolation of the PL spots limits the involvement of spatially resolvable bright neighboring emitters but does not exclude contributions from weakly emitting or dark, spatially unresolved DAPs.

\runin{Conclusion}In summary, we have demonstrated for the first time individually addressable near-surface DAP-based single-photon sources in a disordered array of hydrogen-terminated diamond nanopillars fabricated on the surface of a bulk diamond single crystal. At room temperature and under weak optical excitation, the emitters exhibit one or multiple narrow spectral components with FWHMs of approximately 1--3 nm. Under continuous-wave excitation at 660 nm, the saturation power is as low as \(\sim 2\) \ensuremath{\mu}W, while the maximum detected count rate at saturation reaches 1.12 Mcps.

Photon cross-antibunching between individual spectral components and their strong polarization dependence indicate that these components originate from a common quantum system. To interpret this observation, we propose a model involving multiple nitrogen donors coupled to a shared surface acceptor state. Photon-correlation measurements on microsecond and millisecond timescales reveal two qualitatively distinct types of excitation-power dependence: enhancement and suppression of photon bunching. Taken together, the observed spectral and photon-correlation effects highlight the role of the local charge environment in governing DAP photodynamics, particularly through photoinduced charge-state conversion (N\ensuremath{{}^{0}}/N\ensuremath{{}^{+}}) of nearby nitrogen donors that do not directly participate in radiative recombination but influence the local electric field and the kinetics of the optical cycle.

A natural direction for further investigation is to explore the photophysical properties of individual DAP emitters at different nitrogen concentrations and under applied electromagnetic fields. Varying the nitrogen concentration would enable investigation of the interplay between the formation of radiatively active pairs and the influence of neighboring donors on the stability of the pairs' optical cycle. Combined spectroscopic and photon-correlation measurements under applied fields would help elucidate the mechanisms governing the interaction of DAPs with their local environment and establish conditions for controlling charge dynamics. Such control could pave the way toward stable and reproducible solid-state single-photon sources operating under ambient conditions --- key components for quantum communications and photonic quantum computing.

\label{core-end}
\begin{acknowledgments}
This study was supported by the Ministry of Science and Higher Education of the Russian Federation (Agreement/Grant No. 075-15-2025-609).
\end{acknowledgments}

\runin{Data availability}The data that support the findings of this study are available within the article and its Supplemental Material.
\runin{Conflicts of interest}The authors have no conflicts to disclose.
\nocite{ref28}
\bibliography{references}
\end{document}


\newcommand{\ArticleTitle}{Single-Photon Emission from Near-Surface Donor--Acceptor Pairs in a Disordered Array of Hydrogenated Diamond Nanopillars}

\title{Supplemental Material for\\\ArticleTitle}
\author{A.~M.~Romshin}
\email[Corresponding author: ]{alex_31r@mail.ru}
\affiliation{Prokhorov General Physics Institute of the Russian Academy of Sciences, 119991 Moscow, Russia}
\author{M.~Yu.~Sinitskaya}
\affiliation{Prokhorov General Physics Institute of the Russian Academy of Sciences, 119991 Moscow, Russia}
\author{A.~P.~Bolshakov}
\affiliation{Prokhorov General Physics Institute of the Russian Academy of Sciences, 119991 Moscow, Russia}
\author{A.~A.~Zhivopistsev}
\affiliation{Prokhorov General Physics Institute of the Russian Academy of Sciences, 119991 Moscow, Russia}
\author{M.~M.~Kulagina}
\affiliation{Ioffe Institute, St. Petersburg 194021, Russia}
\author{D.~M.~Kolesnikova}
\affiliation{Ioffe Institute, St. Petersburg 194021, Russia}
\author{Yu.~M.~Zadiranov}
\affiliation{Ioffe Institute, St. Petersburg 194021, Russia}
\author{O.~S.~Kudryavtsev}
\affiliation{Prokhorov General Physics Institute of the Russian Academy of Sciences, 119991 Moscow, Russia}
\author{A.~V.~Gritsienko}
\affiliation{P. N. Lebedev Physical Institute of the Russian Academy of Sciences, 53 Leninskiy Pr., Moscow 119991, Russia}
\author{A.~I.~Galimov}
\affiliation{Ioffe Institute, St. Petersburg 194021, Russia}
\author{A.~S.~Gusev}
\affiliation{National Research Nuclear University MEPhI, 31 Kashirskoe Sh., Moscow 115409, Russia}
\author{A.~A.~Toropov}
\affiliation{Ioffe Institute, St. Petersburg 194021, Russia}
\author{V.~G.~Ralchenko}
\affiliation{Prokhorov General Physics Institute of the Russian Academy of Sciences, 119991 Moscow, Russia}
\author{I.~I.~Vlasov}
\affiliation{Prokhorov General Physics Institute of the Russian Academy of Sciences, 119991 Moscow, Russia}

\maketitle
\section{Sample fabrication and CVD overgrowth}

\begin{figure}[htbp]
\centering
\includegraphics[width=0.5\linewidth]{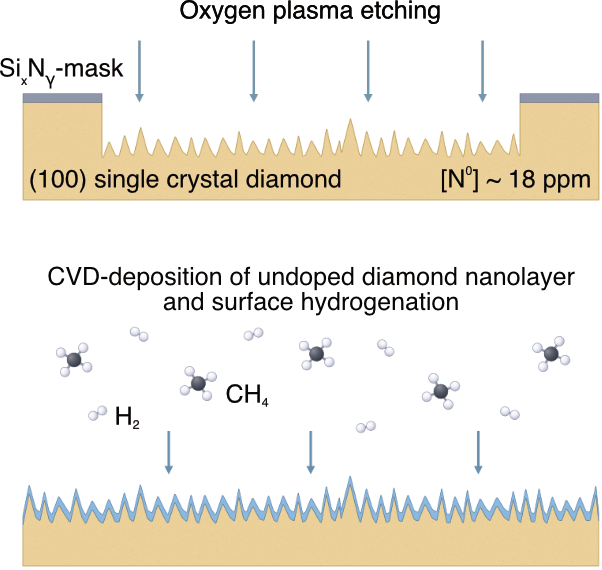}
\caption{Schematic illustration of the fabrication of a disordered array of diamond nanopillars and the formation of a nominally undoped near-surface diamond layer. Upper panel: oxygen plasma etching of (100)-oriented HPHT diamond partially protected by a Si\ensuremath{{}_{x}}N\ensuremath{{}_{y}} mask, resulting in the formation of a nanopillar array in the exposed regions. Lower panel: after mask removal, a nominally undoped diamond layer (shown in blue) is deposited on the nanostructured surface by CVD, followed by hydrogen plasma treatment. The nominal thickness of the CVD layer is 2--5 nm.}
\label{fig:s1}
\end{figure}

A deeply yellow-colored HPHT single-crystal diamond plate with a (100)-oriented surface was used in the experiments. To remove possible surface contaminants, the sample was initially annealed in air at 300 \ensuremath{{}^\circ}C. A 400-nm-thick Si\ensuremath{{}_{x}}N\ensuremath{{}_{y}} layer was subsequently deposited on the diamond surface, and etching windows were defined in the layer by contact optical lithography. Oxygen plasma etching was performed using an STE-ICPe68L system at a diamond etch rate of 40 nm/min. A disordered array of diamond nanopillars was formed in the exposed regions. Prior to CVD growth, the Si\ensuremath{{}_{x}}N\ensuremath{{}_{y}} mask was removed by wet chemical etching in a hydrofluoric acid (HF) solution for 1 min at room temperature. A schematic illustration of the fabrication procedure is presented in Fig.~\ref{fig:s1}.

Epitaxial growth of the diamond layer without intentional nitrogen doping was carried out in an ARDIS-300 microwave plasma chemical vapor deposition (MPCVD) reactor (Optosystems Ltd.) operating at a microwave frequency of 2.45 GHz with a maximum microwave power of 6 kW. The nominal layer thickness was 2--5 nm. A CH\ensuremath{{}_{4}}/H\ensuremath{{}_{2}} gas mixture was used, with hydrogen and methane purities of 99.99999 and 99.9999 vol.\%, respectively. Prior to growth, the sample was ultrasonically cleaned in acetone and placed on a molybdenum holder inside the reactor vacuum chamber.

Diamond growth was performed at a pressure of 77 Torr, a microwave power of 2.5--3 kW, a methane concentration of 0.5\%, and a substrate temperature of 850--860 \ensuremath{{}^\circ}C. The substrate temperature was monitored using a METIS M322 two-color pyrometer (SensorTherm) with a spatial resolution of 0.8 mm. The deposition time ranged from 8 to 30 s. To terminate growth, the microwave plasma was abruptly switched off without a preliminary reduction in microwave power or chamber pressure. Following deposition, the sample was subjected to hydrogen plasma treatment in the same reactor for 10 min under the growth conditions but without methane addition. The approach to forming near-surface DAPs through CVD diamond overgrowth and subsequent hydrogen plasma treatment was described in our previous work~\cite{ref12}.

\section{Determination of nitrogen concentration}

\begin{figure}[htbp]
\centering
\includegraphics[width=0.65\linewidth]{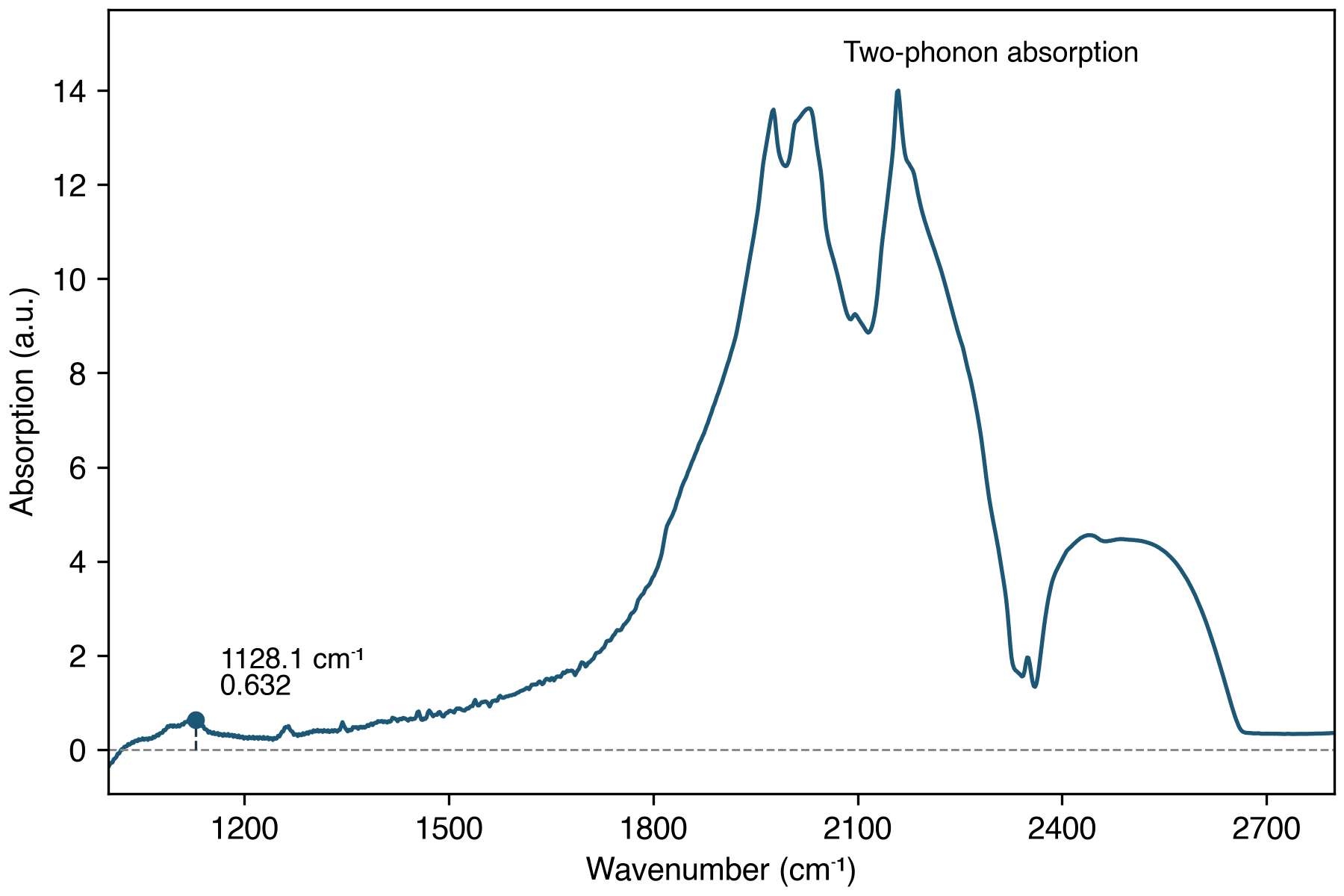}
\caption{IR-absorbance spectrum of C-centers in HPHT diamond substrate.}
\label{fig:s2}
\end{figure}

The nitrogen concentration in the HPHT diamond substrate was determined by Fourier-transform infrared (FTIR) spectroscopy in reflection mode using a PerkinElmer Spectrum 100 spectrometer, based on the absorption intensities of nitrogen-related defects (Fig.~\ref{fig:s2}). The spectra were acquired in the vicinity of the numeral-shaped markers (``7'' and ``3''), in the same region subsequently investigated by PL spectroscopy. The spectra were initially recorded over the 1000--4000 cm\ensuremath{{}^{-1}} range and subsequently normalized to an intensity of 14 for the intrinsic two-phonon absorption band of diamond. This normalization yields spectra equivalent to those of a 1-mm-thick diamond plate, for which calibration coefficients relating absorption intensities to defect concentrations are established.

The concentration of single substitutional nitrogen \(N_{s}\) (C centers) was estimated from the absorption band at 1128 cm\ensuremath{{}^{-1}} using the standard relation \(n_{C}=4.4\times 10^{18}\mu _{1128}cm^{-3},\) where \(\mu _{1128}\) is the normalized absorption intensity at 1128 cm\ensuremath{{}^{-1}}. The resulting concentration of C centers in the investigated diamond substrate was approximately 18 ppm.

\section{SEM and optical measurements}

The surface morphology was characterized by scanning electron microscopy (SEM) using a JEOL JSM-7001F microscope at an accelerating voltage of 4 kV.

The PL and photon correlation measurements of individual emitters were performed using a custom-built confocal optical microscope. The sample was positioned relative to the laser focus using a three-axis piezoelectric positioning stage (piezosystem jena) and monitored with a CMOS camera. A 660 nm laser was used for optical excitation, with powers at the sample ranging from 0.1 to 100 \ensuremath{\mu}W. Both excitation and PL collection were performed through an Olympus 100\ensuremath{\times} objective with a numerical aperture of NA = 0.95. The collected emission was spectrally filtered using a combination of notch filters and angle-tunable longpass and shortpass filters (Semrock). PL spectra were recorded using an Ocean Insight QEPro spectrometer with integration times ranging from 5 to 300 s.

PL detection was performed using Excelitas SPCM-AQRH-14-FC avalanche photodiodes. Individual spectral lines were isolated using angle-tunable Semrock filters (790 nm VersaChrome Edge tunable longpass and shortpass filters). Second-order photon correlation functions \(g^{(2)}(\tau )\) were measured using a Hanbury Brown--Twiss interferometer equipped with two avalanche photodiodes of the same type and a Time Tagger 20 photon timing module (Swabian Instruments). For the multicomponent emitter P4, correlation measurements were also performed on the combined emission from lines L1--L3. Polarization dependences were measured either by varying the direction of linear excitation polarization through rotation of a half-wave plate (\(\lambda /2\)) or by rotating a half-wave plate placed before a fixed analyzer in the detection channel. The PL map was color-coded according to the excitation polarization angle \(\alpha \) corresponding to the maximum PL intensity, defined modulo 180\ensuremath{{}^\circ}.

Time-resolved PL measurements were performed using a separate MicroTime 200 system (PicoQuant) coupled to an Olympus IX71 inverted microscope. Pulsed excitation at 650 nm was provided by a SpectraK supercontinuum laser (NKT Photonics) with a repetition rate of approximately 80 MHz and a pulse duration of less than 50 ps. The PL decay dynamics of a DAP emitter were compared at average excitation powers of 20 and 160 \ensuremath{\mu}W. The PL signal was spectrally isolated using a 720--760 nm bandpass filter, detected by a PDM single-photon avalanche photodiode (Micro Photon Devices; temporal resolution of 35 ps), and processed using a PicoHarp 300 time-correlated single-photon counting (TCSPC) module (PicoQuant).

\subsection{Polarization analysis}
\label{sec:polarization-analysis}

Partial saturation of the excitation transition was described using an effective dipole model~\cite{ref14}. For a fixed excitation power \(P\), the excitation rate and steady-state excited-state population are
\begin{equation}
W(\phi)=\beta P\cos^{2}(\phi-\phi_{0}),
\qquad
p_{\mathrm e}=\frac{W}{W+\gamma},
\end{equation}
where \(\phi\) is the linear excitation polarization angle, \(\phi_{0}\) corresponds to maximum excitation, \(\beta\) is an effective excitation coefficient, and \(\gamma\) is a polarization-independent relaxation rate. The resulting fitting function is
\begin{equation}
I_{\mathrm{exc}}(\phi)=I_{\mathrm{off}}+
I^{\infty}\frac{s\cos^{2}(\phi-\phi_{0})}
{1+s\cos^{2}(\phi-\phi_{0})},
\qquad
s=\frac{\beta P}{\gamma}
=\frac{P}{P_{\mathrm{sat},\parallel}}.
\end{equation}
Here, \(I_{\mathrm{off}}\) is a polarization-independent offset, \(I^{\infty}\) is the saturation signal above this offset, and \(P_{\mathrm{sat},\parallel}\) is the saturation power at \(\phi=\phi_{0}\). This expression reduces to a \(\cos^{2}\) dependence for \(s\ll1\), whereas partial saturation broadens the angular maxima. Saturation alone does not produce a nonzero minimum above \(I_{\mathrm{off}}\).

The detection-polarization dependence was described by
\begin{equation}
I_{\mathrm{det}}(\psi)=I_{\min}+
(I_{\max}-I_{\min})\cos^{2}(\psi-\psi_{0}),
\end{equation}
where \(\psi\) is the analyzer angle and \(\psi_{0}\) corresponds to maximum detected intensity. The fitted orientations represent effective polarization axes rather than a reconstruction of the three-dimensional transition dipoles. For measurements using a rotating half-wave plate, the polarization angle is twice its mechanical rotation angle, with an appropriate calibrated angular offset.

\section{Estimation of the donor--acceptor separation}

The characteristic donor--acceptor separation was estimated using the previously established dependence of the layer thickness corresponding to the maximum ensemble PL intensity on the excitation photon energy \(d_{\mathrm{max}}(E_{\mathrm{exc}})=\frac{A}{E_{\mathrm{exc}}-E_{\infty}}+d_{\mathrm{min}}\) (~\cite{ref12}, Fig.~2c of that reference).

Using the parameters \(A=0.29\) eV\ensuremath{\cdot}nm, \(E_{\infty }=1.75\) eV, and \(d_{\mathrm{min}}=1.3\) nm, extrapolation of this dependence to an excitation wavelength of 660 nm (\(E_{\mathrm{exc}}\approx 1.879\) eV) yields \(d_{\mathrm{max}}\approx 3.6\) nm. Extending this dependence to the nanostructured surface assumes the applicability of the same selective resonant excitation model. The resulting value was used as a model-based estimate of the characteristic donor--acceptor separation in optically addressed DAPs rather than as a direct measurement of the CVD layer thickness.

\section{Analysis of power-dependent PL spectra}

For each excitation power, the narrow spectral components were fitted with Gaussian functions after subtraction of a slowly varying spectral background: \(S(\lambda)=\sum_{l=1}^{N_{\mathrm{lines}}}H_l\exp\!\left[-\frac{(\lambda-\lambda_l)^2}{2\sigma_l^2}\right]\).

For single-line spectra, one Gaussian component was used, whereas multicomponent spectra were fitted using the minimum number of Gaussian functions required to reproduce the resolved peaks. During sequential fitting of the excitation-power series, the parameters obtained for the preceding spectrum were used as initial guesses for the next one. For each spectral component, the peak position \(\lambda _{l}\) and the full width at half maximum (FWHM), \(\Gamma _{\lambda ,l}=2\sqrt{2\ln 2}\cdot \sigma _{l}\) were extracted. The peak wavelengths were subsequently converted into photon energies, \(E_{l}=hc/\lambda _{l}\).

The saturating spectral shift was described using an effective two-state model of charge-state conversion in the local environment: \(\frac{dx}{dt}=\beta P(1-x)-k_{r}x\), \(x(P)=\frac{P}{P+P_{c}}\), \(P_{c}=\frac{k_{r}}{\beta }\). Here, \(x\) is the fraction of defects in the converted charge state, while \(\beta P\) and \(k_{r}\) are the forward and reverse transition rates, respectively. Within the mean-field approximation, the local electric field was expressed as \(\overline{F(P)}=F_{0}+f x_{E}\), where \(F_{0}\) is the initial electric field and \(f\) is the change in the mean electric field at saturation. Substituting this expression into the equation describing the linear and quadratic Stark response yields \(E(P)=E_{0}-Ax_{E}(P)-Bx_{E}^{2}(P)\), \(x_{E}(P)=\frac{P}{P+P_{c,E}}\). Here, \(E_{0}\) is the extrapolated transition energy at \(P\to 0\), while \(A\) and \(B\) are effective coefficients associated with the linear and quadratic terms in \(x_{E}\), respectively. For a nonzero initial electric field \(F_{0}\), the coefficient \(A\) also incorporates the cross term arising from the quadratic Stark effect. The model linear in \(x_{E}\) corresponds to the limiting case of \(B=0\).

The emission linewidths in the wavelength domain were described independently using the phenomenological expression \(\Gamma _{\lambda }(P)=\sqrt{\Gamma _{\lambda ,0}^{2}+C_{\lambda }x_{\Gamma }(P)}\), \(x_{\Gamma }(P)=\frac{P}{P+P_{c,\Gamma }}\), where \(\Gamma _{\lambda ,0}\) is the extrapolated FWHM at \(P\to 0\), and \(C_{\lambda}\geq 0\) is a coefficient with units of squared wavelength. This expression corresponds to the addition of variances of independent Gaussian broadening contributions, assuming that the additional variance scales with the saturating population fraction \(x_{\Gamma }(P)\).

\section{Kinetic model of photon correlations}

In the four-level kinetic model, the state populations satisfy the following rate equations: \(p_{2}'=k_{12}p_{1}-(k_{21}+k_{23}+k_{24})p_{2}\), \(p_{j}'=k_{2j}p_{2}-k_{j1}p_{j}\), \(p_{1}=1-p_{2}-p_{3}-p_{4}\), where \(k_{12}\) is the optical excitation rate, \(k_{21}\) is the total relaxation rate from state 2 to state 1, and \(k_{2j}\) and \(k_{j1}\) are the population and depopulation rates of the dark states, respectively.

The detection of a photon emitted during the radiative transition \(2\to 1\) establishes the initial conditions \(p_{1}(0)=1\), \(p_{2,3,4}(0)=0\). The conditional emission intensity at a subsequent delay time \(\tau \) is proportional to \(\gamma_r\,p_2(\tau\mid 1)\), whereas the steady-state emission intensity is proportional to \(\gamma _{r}\cdot p_{2}^{\mathrm{ss}}\), where \(\gamma _{r}\) is the radiative transition rate. Normalizing the conditional emission intensity to its steady-state value yields the second-order correlation function \(g^{(2)}(\tau )=\frac{p_{2}(\left|\tau \right| |p_{1}(0)=1)}{p_{2}^{\mathrm{ss}}}\). This representation directly relates the measured photon correlations to the evolution of state populations following photon emission~\cite{ref20,ref28}.

\clearpage

\section{Additional photon-correlation and polarization data}

\begin{figure}[htbp]
\centering
\includegraphics[width=1.0\linewidth]{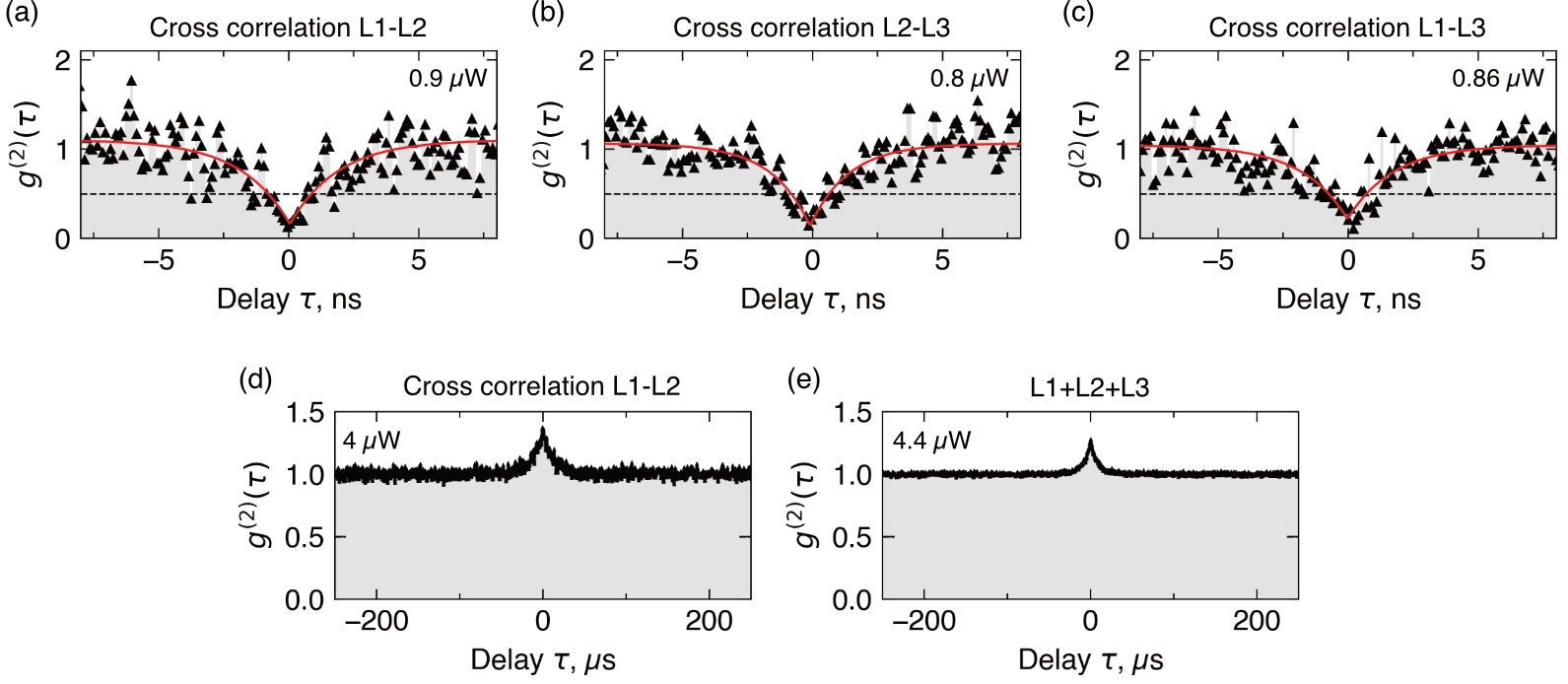}
\caption{Second-order photon correlation functions \(g^{(2)}(\tau )\) of emitter P4 measured with different spectral components selected in the detection channels of the Hanbury Brown--Twiss interferometer. (a--c) Cross-correlation functions demonstrating photon antibunching between spectral components: (a) L1 and L2 (0.9 \ensuremath{\mu}W), (b) L2 and L3 (0.8 \ensuremath{\mu}W), and (c) L1 and L3 (0.86 \ensuremath{\mu}W). (d, e) Second-order correlation functions demonstrating photon bunching on the microsecond timescale: (d) cross-correlation between components L1 and L2 (4 \ensuremath{\mu}W) and (e) autocorrelation of the combined emission from components L1 + L2 + L3 (4.4 \ensuremath{\mu}W). Red curves represent fits to the experimental data. Horizontal dashed lines in panels (a--c) indicate the level of \(g^{(2)}(0)=0.5\).}
\label{fig:s3}
\end{figure}

\begin{figure}[htbp]
\centering
\includegraphics[width=0.65\linewidth]{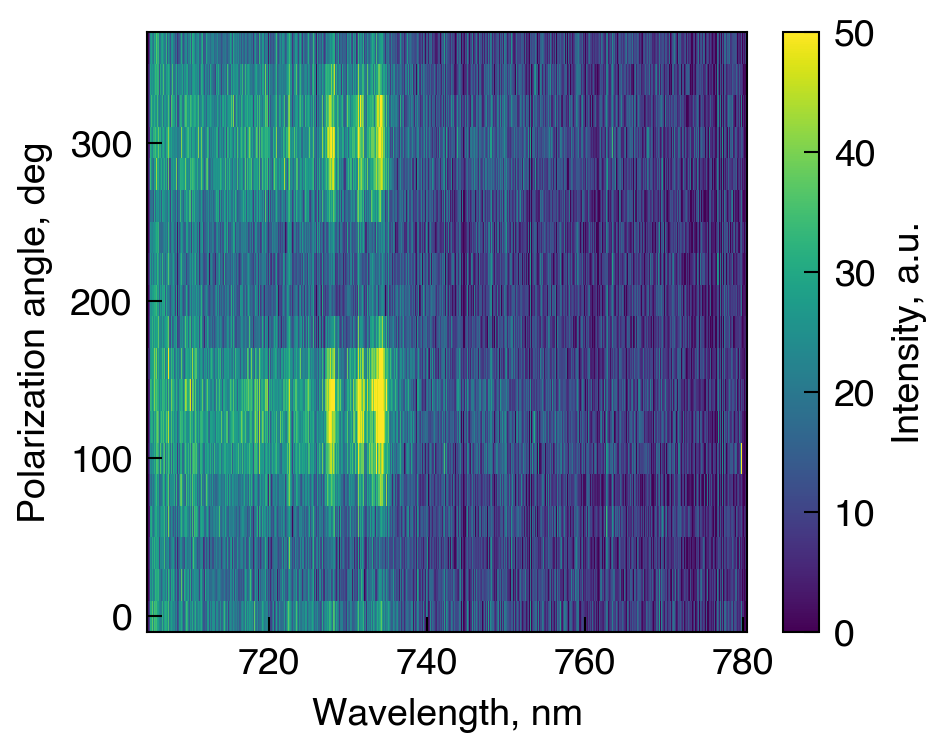}
\caption{Spectrally resolved polarization dependence of the PL of emitter P4, measured by rotating a half-wave plate (\(\lambda /2\)) placed before the analyzer in the detection channel. The color scale represents the PL intensity.}
\label{fig:s4}
\end{figure}

\begin{figure}[htbp]
\centering
\includegraphics[width=1.0\linewidth]{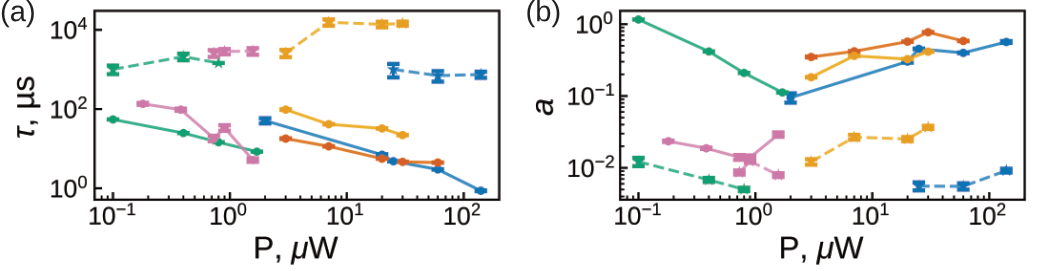}
\caption{Excitation-power dependences of the characteristic times \(\tau _{\mathrm{bl},i}\)(a) and amplitudes \(a_{i}\) (b) of photon bunching components for the investigated DAP emitters. Different colors correspond to different emitters, while solid and dashed lines distinguish the shorter and longer relaxation components, respectively, according to the energy level model described in the main text.}
\label{fig:s5}
\end{figure}

Figures~\ref{fig:s3}--\ref{fig:s5} present the additional spectrally resolved photon correlations, polarization-dependent spectra, and excitation-power dependences discussed in the main text.

\clearpage
\input{main.bbl}